\documentclass[journal]{IEEEtran}

\ifCLASSINFOpdf
\else
   \usepackage[dvips]{graphicx}
\fi
\usepackage{url}

\usepackage{amsmath,amsfonts}
\usepackage{algorithmic}
\usepackage{algorithm}
\usepackage{array}
\usepackage[caption=false,font=normalsize,labelfont=sf,textfont=sf]{subfig}
\usepackage{textcomp}
\usepackage{stfloats}
\usepackage{url}
\usepackage{verbatim}
\usepackage{graphicx}
\usepackage{cite}
\usepackage{float}
\usepackage{subcaption}
\usepackage{xcolor}
\usepackage{amssymb}
\usepackage{bm}
\usepackage{diagbox}
\usepackage[labelsep=period]{caption}
\usepackage{caption}
\begin{document}
\title{Learning-Assisted Multi-Target Direct Localization in Cooperative ISAC Networks}
 
\author{Sining Liu, \IEEEmembership{Student Member, IEEE}, Dawei Gao, \IEEEmembership{Member, IEEE}, Xuepan Zhang, Zhiguo Shi, \IEEEmembership{Fellow, IEEE}, Guisheng Liao, \IEEEmembership{Senior Member, IEEE}

\thanks{This work is supported in part by the National Natural Science Foundation of China under Grant 62431021 and 62301394. (Corresponding author: Guisheng Liao). The authors are with the National Key Laboratory of Radar Signal Processing, Xidian University, Xi’an 710071, China, and also with the College of Information Science and Electronic
 Engineering, Zhejiang University, Hangzhou 310027, China (e-mail: liusining@stu.xidian.edu.cn; gaodawei@xidian.edu.cn; xpzhang7@163.com; shizg@zju.edu.cn; gsliao@xidian.edu.cn)}
}

\maketitle

\begin{abstract}
This letter proposes a learning-assisted multi-target direct localization framework for cooperative integrated sensing and communication networks. A candidate-aware gated U-Net fuses link-wise likelihood maps to identify a compact set of promising target locations, thereby reducing the global search space. The resulting candidates are jointly screened using a variable-projection criterion based on the original complex observations, followed by Levenberg--Marquardt refinement for continuous position estimation. Simulations demonstrate improved candidate reliability and localization accuracy close to global joint direct position determination with substantially reduced computational cost.
\end{abstract}


\IEEEpeerreviewmaketitle

\section{Introduction}
\IEEEPARstart{C}{ooperative} integrated sensing and communication (ISAC) networks exploit spatially distributed transmitting and receiving nodes to provide enhanced geometric diversity and sensing coverage for target localization \cite{10736660,11184827}. Conventional localization methods generally follow a two-step architecture, where intermediate parameters such as bistatic ranges, delays, or angles are first estimated and subsequently fused to recover the target positions \cite{Noroozi2015BR,liu2025improved,liu2026sqp}. Such processing is computationally attractive but may suffer from information loss and error propagation caused by imperfect intermediate-parameter estimation. Direct position determination (DPD) instead processes the multi-link observations jointly in the position domain and avoids explicit intermediate-parameter estimation \cite{Weiss2004DPD,BarShalom2011DPD}. However, for multiple targets, conventional DPD requires a joint search over all target positions, whose complexity increases rapidly with both the number of targets and the spatial-grid resolution \cite{Amar2007Decoupled,Hao2021ISDPD}. This computational burden becomes particularly restrictive for cooperative ISAC systems involving multiple sensing links and fine spatial grids.

\begin{figure}[!t]
    \centering
    \includegraphics[width=3.5in]{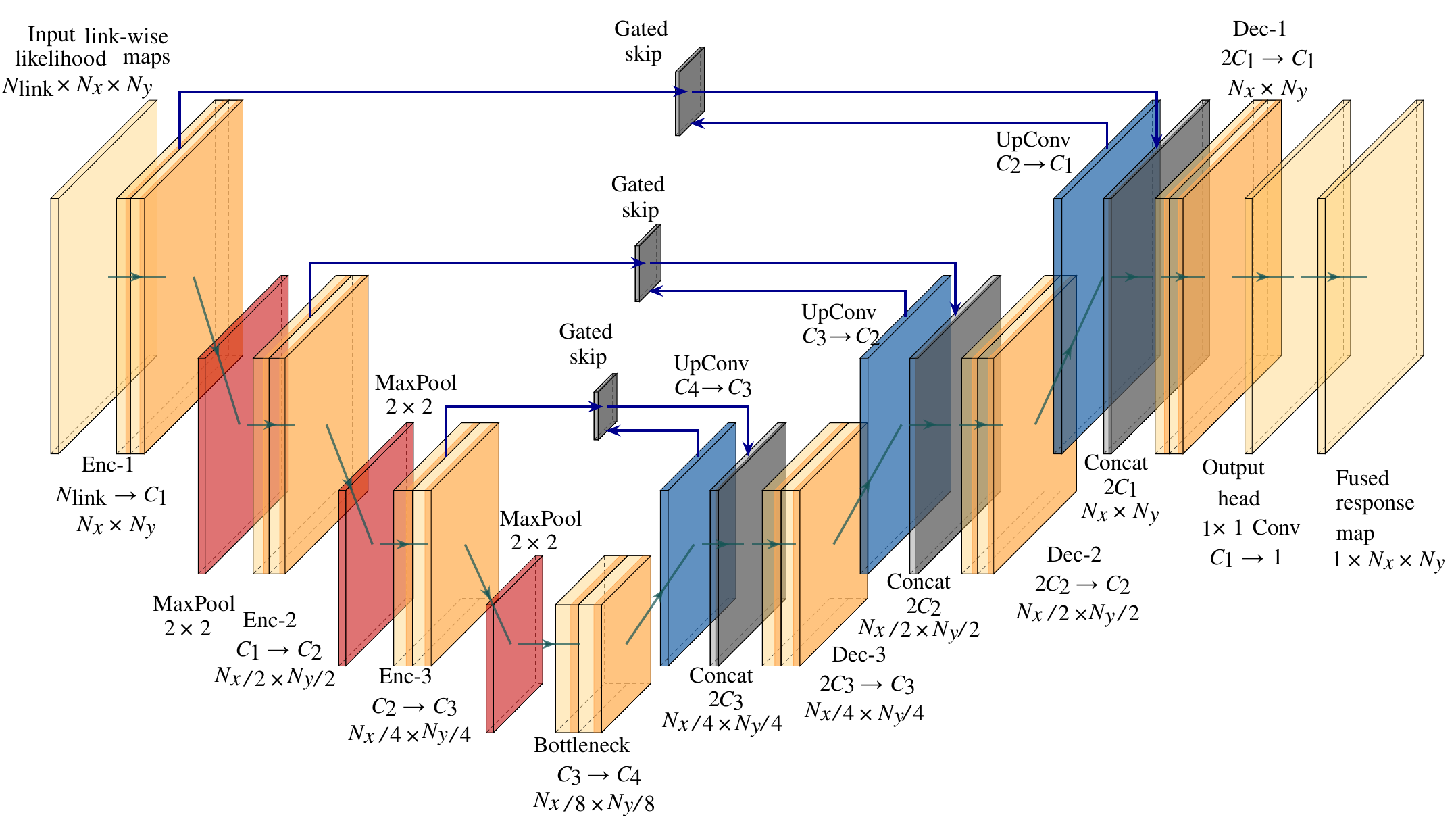}
    \caption{Architecture of the proposed candidate-aware gated U-Net.}
    \label{fig:gated_unet}
\end{figure}

Several approaches have been investigated to reduce the complexity of multi-target direct localization. Decoupled and alternating methods replace the original high-dimensional search with a sequence of lower-dimensional subproblems, while importance-sampling approaches approximate the multidimensional likelihood surface using a limited number of evaluations \cite{Amar2007Decoupled,Hao2021ISDPD}. More recently, learning-based localization has been explored to accelerate spatial inference or directly estimate source positions from distributed observations \cite{Chen2018NNDPD,Gong2024CCNN,10888115}. These methods demonstrate the potential of data-driven processing for complexity reduction. Nevertheless, model-driven methods still require repeated evaluations of the physical localization criterion, whereas purely data-driven estimators generally embed the final localization operation into the learned mapping itself and do not explicitly reuse the original complex observations for candidate validation and continuous refinement. This motivates a hybrid strategy in which learning is used to identify promising spatial regions, while model-based processing retains the physical consistency of the final position estimates \cite{Shlezinger2023ModelBasedDL}. 

Accordingly, this letter develops a learning-assisted multi-target direct localization framework for cooperative ISAC networks. Link-wise likelihood maps are first fused by a candidate-aware gated U-shaped convolutional neural network (U-Net) to generate a compact set of promising target locations \cite{Schlemper2019AttentionGate}. A focal--Dice--coverage objective is introduced to improve response-map fidelity and all-target candidate retention \cite{Lin2017Focal}. The resulting candidates are then jointly screened using a variable-projection (VP) criterion constructed from the original complex observations \cite{o2013variable}, followed by Levenberg--Marquardt (LM) refinement for continuous-domain localization \cite{more2006levenberg}. The methodological advance lies in gated, coverage-aware candidate generation that
restricts the joint multi-target DPD search,
rather than in modifying the conventional
VP or LM solvers. The main contributions are summarized as follows:
\begin{itemize}
    \item A gated fusion network is developed to exploit spatial consistency across sensing links and suppress ambiguous ridge and sidelobe responses. A coverage-oriented training objective is further introduced to improve the retention of all target candidates.
    \item The learned candidate set is used to restrict the search domain of
    the concentrated multi-target DPD criterion, reducing the combinatorial
    search from the full spatial grid to a compact set of candidate
    combinations without replacing the original physical localization model.
    \item VP-based nuisance-parameter elimination and LM refinement are
    integrated with the learned front end to screen multi-target hypotheses
    using the original observations and obtain continuous-valued position
    estimates without exhaustive fine-grid search.
\end{itemize}

\section{System Model}
\label{sec:system_model}

Consider a cooperative ISAC system consisting of $N$ transmit stations
and $M$ receive stations at known locations with synchronized clocks. The transmit and receive stations are equipped with antenna arrays and cooperatively observe a known number $Q$ of stationary point targets in a two-dimensional surveillance region. An
orthogonal frequency division multiplexing (OFDM) waveform with $N_s$ subcarriers and $T_s$ OFDM symbols is employed, where $\Delta f$ denotes the subcarrier spacing. Assuming that the targets remain stationary over the observation interval, Doppler-induced phase variations are neglected.

Let $\mathbf t_n$, $\mathbf r_m$, and $\mathbf p_q$ denote the positions of
the $n$-th transmitter, the $m$-th receiver, and the $q$-th target,
respectively. The bistatic propagation distance is
\begin{equation}
d_{n,m,q}
=
\left\|\mathbf p_q-\mathbf t_n\right\|_2
+
\left\|\mathbf p_q-\mathbf r_m\right\|_2 ,
\label{eq:bistatic_distance}
\end{equation}
with the corresponding delay $\tau_{n,m,q}=d_{n,m,q}/c$, where $c$ is the propagation speed. Let $\vartheta_{n}^{t}(\mathbf p)$ and
$\vartheta_{m}^{r}(\mathbf p)$ denote the departure and arrival
angle parameters associated with a hypothetical target at $\mathbf p$,
respectively. For the adopted uniform planar array (UPA), they collect the corresponding azimuth angles. The transmit and receive steering vectors are denoted
by $\mathbf a_t({\vartheta}_{n}^{t}(\mathbf p))$ and
$\mathbf a_r({\vartheta}_{m}^{r}(\mathbf p))$, respectively,
with the standard UPA response adopted as in~\cite{10888115}.

Since the transmitted OFDM waveforms are known, matched processing separates
the echoes associated with different transmitters \cite{berger2010signal}, and each transmitter--receiver pair is treated as an individual sensing link. For the
$(n,m)$ link, the observation on the $i$-th subcarrier and the $t$-th OFDM
symbol is modeled as
\begin{equation}
\mathbf y_{n,m,i}(t)
=
\sum_{q=1}^{Q}
\alpha_{n,m,q}\,
\mathbf b_{n,m,i}(t;\mathbf p_q)
+
\mathbf z_{n,m,i}(t),
\label{eq:link_observation}
\end{equation}
where $\alpha_{n,m,q}$ is the unknown complex coefficient associated with
the $q$-th target, and $\mathbf z_{n,m,i}(t)$ denotes additive complex
Gaussian noise. The response of a hypothetical target at position $\mathbf p$ is
\begin{equation}
\mathbf b_{n,m,i}(t;\mathbf p)
=
e^{-j2\pi i\Delta f\,\tau_{n,m}(\mathbf p)}
\mathbf a_r\!\left(\boldsymbol{\vartheta}^{r}_{m}(\mathbf p)\right)
\mathbf a_t^{H}\!\left(\boldsymbol{\vartheta}^{t}_{n}(\mathbf p)\right)
\mathbf x_{n,i}(t),
\label{eq:position_response}
\end{equation}
where $\mathbf x_{n,i}(t)$ is the known transmitted signal. Thus, $\mathbf b_{n,m,i}(t;\mathbf p)$ jointly incorporates the frequency-domain delay response and the transmit--receive spatial response.

The observations over all subcarriers and OFDM symbols are compactly stacked as
\begin{equation}
\mathbf y_{n,m}
=
\operatorname{col}_{t,i}
(\mathbf y_{n,m,i}(t)
),
\label{eq:stacked_observation}
\end{equation}
and the corresponding space--frequency steering vector is
\begin{equation}
\mathbf g_{n,m}(\mathbf p)
=
\operatorname{col}_{t,i}
(\mathbf b_{n,m,i}(t;\mathbf p)),
\label{eq:stacked_steering}
\end{equation}
where $\operatorname{col}_{t,i}(\cdot)$ stacks the quantities for
$t=1,\ldots,T_s$ and $i=0,\ldots,N_s-1$. For notational simplicity, the $NM$ transmitter--receiver pairs are indexed by $\ell=1,\ldots,N_{\rm link}$, where $N_{\rm link}=NM$. Let $\mathbf P=[\mathbf p_1,\ldots,\mathbf p_Q]$ collect the target positions. The multi-target steering matrix of the $\ell$-th link is
\begin{equation}
\mathbf A_{\ell}(\mathbf P)
=
\left[
\mathbf g_{\ell}(\mathbf p_1),
\ldots,
\mathbf g_{\ell}(\mathbf p_Q)
\right].
\label{eq:multi_target_steering}
\end{equation}

Accordingly, the stacked observation admits the compact representation
\begin{equation}
\mathbf y_{\ell}
=
\mathbf A_{\ell}(\mathbf P)\boldsymbol{\alpha}_{\ell}
+
\mathbf n_{\ell},
\label{eq:compact_model}
\end{equation}
where $\boldsymbol{\alpha}_{\ell}=[\alpha_{\ell,1},\ldots,\alpha_{\ell,Q}]^{T}$ contains the unknown target coefficients. This compact model preserves both
the delay and array information of each sensing link and forms the basis for
the likelihood-map construction and multi-target direct localization in the
following section.

\section{Proposed Learning-Assisted Multi-Target Direct Localization}
\label{sec:proposed}

The proposed framework combines learning-based candidate generation with
model-based joint refinement. Link-wise likelihood maps are first constructed
from the distributed observations and fused to identify a compact set of
promising target locations. These candidates are then jointly screened using
the original complex observations and refined in the continuous position
domain. In this way, learning reduces the effective search space, whereas the
final estimates remain constrained by the physical signal model. The offline training and online localization procedure is summarized in
Table~\ref{tab:algorithm_flow}.

\subsection{Likelihood-Map Fusion and Candidate Generation}
\label{subsec:candidate_generation}

For a candidate position $\mathbf p$, the normalized matched response of the $\ell$-th sensing link is defined as
\begin{equation}
S_{\ell}(\mathbf p)
=
\frac{
\left|\mathbf g_{\ell}^{H}(\mathbf p)\mathbf y_{\ell}\right|^{2}
}{
\|\mathbf g_{\ell}(\mathbf p)\|_{2}^{2}
\|\mathbf y_{\ell}\|_{2}^{2}
}.
\label{eq:matched_response}
\end{equation}

For an $N_x\times N_y$ spatial grid with points
$\mathbf p_{u,v}$, the link-wise likelihood
maps are obtained as
\begin{equation}
B_\ell(u,v)=
\frac{S_\ell(\mathbf p_{u,v})}
{\displaystyle\max_{\ell',u',v'}
S_{\ell'}(\mathbf p_{u',v'})}.
\label{eq:likelihood_maps}
\end{equation}

The shared normalization preserves relative matched-response levels across links. The stacked maps
$\mathbf B\in\mathbb R^{
N_{\mathrm{link}}\times N_x\times N_y}$
are fused by the candidate-aware gated U-Net shown in Fig.~\ref{fig:gated_unet}. The shared spatial grid enables the symmetric
U-Net encoder--decoder to exploit multiscale
spatial and cross-link features, while gated
skip connections suppress ambiguous local
responses. At scale $s$, the gated
encoder feature is written compactly as
\begin{equation}
\widetilde{\mathbf E}_s
=
\sigma\!(
\boldsymbol{\psi}_s*
\delta(\mathbf W_{e,s}*\mathbf E_s+\mathbf W_{d,s}*\mathbf D_s)
)\odot\mathbf E_s.
\label{eq:gated_skip}
\end{equation}

Here, $*$ denotes convolution, $\delta(\cdot)$ is the nonlinear
activation, $\sigma(\cdot)$ denotes the sigmoid function, and
$\mathbf W_{e,s}$, $\mathbf W_{d,s}$, and $\boldsymbol{\psi}_s$
are learnable transformations. $\mathbf E_s$ and $\mathbf D_s$ denote the encoder and upsampled
decoder features, respectively \cite{Schlemper2019AttentionGate}. A $1\times1$ convolutional output head maps the final decoder features to a single-channel fused response map $\mathbf Z\in\mathbb R^{N_x\times N_y}$. To improve both response-map quality and all-target candidate retention, the network is trained using
\begin{equation}
\mathcal L
=
\mathcal L_{\rm focal}
+
\lambda_{\rm D}\mathcal L_{\rm Dice}
+
\lambda_{\rm C}\mathcal L_{\rm cov}.
\label{eq:total_loss}
\end{equation}

Let $Z_{\mathbf u}$ denote the raw network response and
$P_{\mathbf u}=\sigma(Z_{\mathbf u})\in(0,1)$ the corresponding bounded
response used for loss evaluation. The target response is constructed as
$H_{\mathbf u}=\max_q\exp\!\left(-\|\mathbf p_{\mathbf u}-\mathbf p_q\|_2^2/(2\sigma_H^2)\right)$,
where $\mathbf p_{\mathbf u}$ denotes the spatial coordinate of grid point
$\mathbf u$ and $\sigma_H$ controls the target-response width. The three terms are
\begin{equation}
\footnotesize
    \begin{gathered}
\mathcal L_{\rm focal}
=
-\frac{1}{N_+}
\left[
\sum_{\mathbf u\in\Omega_+}
(1-P_{\mathbf u})^\alpha\log(P_{\mathbf u}+\epsilon)
\right.
\nonumber\\
\left.
+
\sum_{\mathbf u\notin\Omega_+}
(1-H_{\mathbf u})^\beta
P_{\mathbf u}^{\alpha}
\log(1-P_{\mathbf u}+\epsilon)
\right],\\
\mathcal L_{\rm Dice}
=
1-
\frac{
2\sum_{\mathbf u}P_{\mathbf u}H_{\mathbf u}+\epsilon
}{
\sum_{\mathbf u}P_{\mathbf u}
+
\sum_{\mathbf u}H_{\mathbf u}
+\epsilon
}\\
\mathcal L_{\rm cov}
=
-\frac{1}{Q}\sum_{q=1}^{Q}\log(s_q+\epsilon),
\quad
s_q=
\sum_{\mathbf u\in\mathcal N_q}
\frac{
e^{P_{\mathbf u}/\tau}
}{
\sum_{\mathbf v\in\mathcal N_q}e^{P_{\mathbf v}/\tau}
}
P_{\mathbf u},
    \end{gathered}
\end{equation}
where $\Omega_+$ contains the target-centered grid locations and
$\mathcal N_q=\{u:\|\mathbf p_u-\mathbf p_q\|_2\le r_{\mathrm{tr}}\}$
denotes the grid points within a radius
$r_{\mathrm{tr}}$ of the $q$-th target. Here, $N_+=|\Omega_+|$ and $\epsilon>0$ is a small constant for numerical stability. The focal and Dice terms address foreground
imbalance and spatial overlap \cite{Lin2017Focal}, respectively,
while the coverage term encourages responses
near each target, complementing the gated
suppression of ambiguous peaks.

\begin{figure}[!t]
    \centering
\includegraphics[width=\linewidth, height=1\textheight, keepaspectratio]{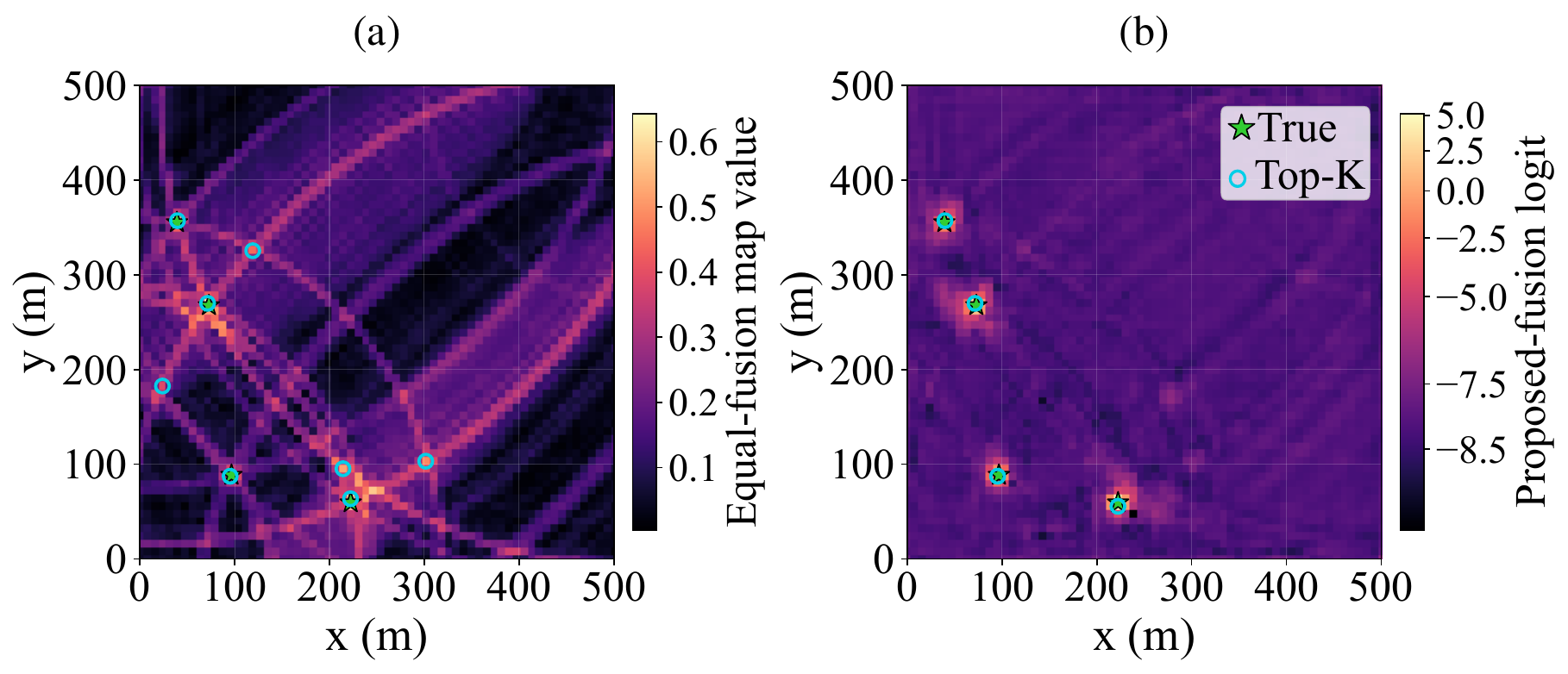}
    \caption{Comparison of fusion results for a
representative realization.
(a) equal-weight fusion.
(b) proposed learning-based fusion.}
    \label{fig:fusion_results}
\end{figure}

During inference, non-maximum suppression (NMS) is directly applied to
$\mathbf Z$, and the $K$ strongest local maxima are retained as $\mathcal C=\{\mathbf c_1,\ldots,\mathbf c_K\}.$ Fig.~\ref{fig:fusion_results} illustrates the candidate-generation process in a representative four-target scenario. While equal-weight fusion retains ambiguous ridge intersections, the proposed
network concentrates multi-link evidence
around the target locations, providing
more reliable Top-$K$ candidates for
subsequent refinement.

\subsection{Model-Based Candidate Screening and Continuous Refinement}
\label{subsec:model_refinement}

The $K$ locations in $\mathcal C$ provide promising single-target candidates,
but their learned responses do not explicitly measure the joint consistency
of multiple targets with the original complex observations. We therefore
construct the feasible $Q$-target hypotheses as
\begin{equation}
\mathcal S_{\mathcal C}
=
\left\{
[\mathbf c_{r_1},\ldots,\mathbf c_{r_Q}]
:
1\leq r_1<\cdots<r_Q\leq K
\right\},
\label{eq:candidate_hypotheses}
\end{equation}
which contains $\binom{K}{Q}$ combinations. For a hypothesized position matrix $\mathbf P$, the unknown complex coefficients in \eqref{eq:compact_model} are eliminated by VP \cite{o2013variable}. Define the orthogonal-complement projector of the $\ell$-th link as
\begin{equation}
\boldsymbol{\Pi}_{\ell}^{\perp}(\mathbf P)
=
\mathbf I-
\mathbf A_{\ell}(\mathbf P)
\mathbf A_{\ell}^{\dagger}(\mathbf P),
\label{eq:vp_projector}
\end{equation}
where $(\cdot)^{\dagger}$ denotes the Moore--Penrose pseudoinverse. The
resulting concentrated multi-link criterion is
\begin{equation}
J(\mathbf P)
=
\sum_{\ell=1}^{N_{\rm link}}
\left\|
\boldsymbol{\Pi}_{\ell}^{\perp}(\mathbf P)\mathbf y_{\ell}
\right\|_{2}^{2}.
\label{eq:concentrated_dpd}
\end{equation}

\begin{table}[!b]
\centering
\caption{Offline training and online processing stages of the proposed framework.}
\label{tab:algorithm_flow}
\renewcommand{\arraystretch}{1.05}
\setlength{\tabcolsep}{3pt}
\begin{tabular}{cp{0.78\columnwidth}}
\hline
\textbf{Stage} & \textbf{Operation} \\
\hline
Offline &
Train the candidate-aware gated U-Net by minimizing
\eqref{eq:total_loss}. \\

1 &
Construct the link-wise likelihood maps
$\{\mathbf B_\ell\}_{\ell=1}^{N_{\rm link}}$
using \eqref{eq:matched_response}--\eqref{eq:likelihood_maps}. \\

2 &
Fuse the likelihood maps to obtain $\mathbf Z$ and apply NMS to retain
the Top-$K$ candidate set $\mathcal C$. \\

3 &
Form all $Q$-target hypotheses $\mathcal S_{\mathcal C}$ and evaluate the concentrated criterion in \eqref{eq:concentrated_dpd}. \\

4 &
Select the minimum-cost hypothesis as $\mathbf P^{(0)}$. \\

5 &
Starting from $\mathbf P^{(0)}$, perform central-difference LM refinement
until convergence and output $\widehat{\mathbf P}$. \\
\hline
\end{tabular}
\end{table}

Conventional global DPD minimizes \eqref{eq:concentrated_dpd} over all
$Q$-target combinations on the spatial grid. In contrast, the proposed
scheme restricts the same physical criterion to $\mathcal S_{\mathcal C}$
\begin{equation}
\mathbf P^{(0)}
=
\underset{\mathbf P\in\mathcal S_{\mathcal C}}{\arg\min}\;
J(\mathbf P).
\label{eq:vp_initialization}
\end{equation}

Thus, the number of joint evaluations is reduced from approximately
$\binom{N_g}{Q}$ to $\binom{K}{Q}$, where $N_g=N_xN_y$ and $K\ll N_g$.  Since $\mathbf P^{(0)}$ remains restricted to the discrete grid, LM
refinement is subsequently performed in the continuous position domain \cite{more2006levenberg}. Let
$\boldsymbol{\eta}=[x_1,y_1,\ldots,x_Q,y_Q]^{T}$ and define the VP residuals
as
\begin{equation}
\mathbf e_{\ell}(\boldsymbol{\eta})
=
\boldsymbol{\Pi}_{\ell}^{\perp}(\boldsymbol{\eta})\mathbf y_{\ell},
\quad
\mathbf r(\boldsymbol{\eta})
=
\operatorname{col}_{\ell}
(
\Re\{\mathbf e_{\ell}\},
\Im\{\mathbf e_{\ell}\}
).
\label{eq:vp_residual}
\end{equation}

The Jacobian is evaluated by central differences. Its $j$-th column is
approximated as
\begin{equation}
[\mathbf J_r(\boldsymbol{\eta})]_{:,j}
\approx
\frac{
\mathbf r(\boldsymbol{\eta}+h\mathbf q_j)
-
\mathbf r(\boldsymbol{\eta}-h\mathbf q_j)
}{
2h
},
\label{eq:central_difference}
\end{equation}
where $\mathbf q_j$ is the $j$-th canonical basis vector and $h$ is a small
spatial perturbation. The steering matrices and VP projectors are recomputed
for each perturbed position. At iteration $k$, the LM increment is obtained
by solving
\begin{equation}
\left[
(\mathbf J_r^{(k)})^{T}\mathbf J_r^{(k)}
+
\mu_k\mathbf I
\right]
\Delta\boldsymbol{\eta}^{(k)}
=
-
(\mathbf J_r^{(k)})^{T}\mathbf r^{(k)},
\label{eq:lm_update}
\end{equation}
followed by
$\boldsymbol{\eta}^{(k+1)}
=\boldsymbol{\eta}^{(k)}+\Delta\boldsymbol{\eta}^{(k)}$, where $\mu_k>0$ is the LM damping parameter. The iterations terminate when the position increment or cost variation falls
below a prescribed threshold, or when the maximum number of iterations is
reached.

\section{Simulation Results}
\label{sec:simulation}

We evaluate the proposed method in a cooperative
ISAC network, with simulation and training
parameters summarized in
Table~\ref{tab:simulation_parameters}.
Training and test samples are independently
generated with target positions uniformly
distributed over the continuous surveillance
region and equal-magnitude scattering
coefficients with independent phases uniformly
distributed over $[0,2\pi)$ across targets
and sensing links.
For evaluation, position root-mean-square
error (RMSE) is computed over all Monte Carlo
trials, including localization failures,
after optimal one-to-one target matching.
Candidate-set failure occurs when any target
lacks a retained candidate within $r_{\mathrm{cov}}$. The experiments evaluate localization accuracy,
network ablations, parameter sensitivity,
and computational efficiency.

\begin{table}[!b]
\centering
\caption{Main Simulation and Algorithm Parameters.}
\label{tab:simulation_parameters}
\renewcommand{\arraystretch}{1.05}
\setlength{\tabcolsep}{4pt}
\begin{tabular}{lc}
\hline
\textbf{Parameter} & \textbf{Value} \\
\hline
Number of transmitters/receivers
    & $2/2$ \\
Tx/Rx array configuration
    & $4\times4$ UPA \\
Transmitter positions $(\mathbf{t}_1,\mathbf{t}_2)$
    & $(-80,170),(570,390)$ m \\
Receiver positions $(\mathbf{r}_1,\mathbf{r}_2)$
    & $(110,-60),(430,560)$ m \\
Surveillance region
    & $500\times500$ m$^2$ \\
OFDM parameters $(N_s,T_s,\Delta f)$
    & $96,16,210.52$ kHz \\
Signal-to-noise ratio (SNR) range
    & $0$ dB  ($-5$ to $20$ dB) \\
Number of targets $Q$
    & $2$ ($1$--$5$) \\
Likelihood-map resolution $G$
    & $64$ ($32,96,128$) \\
Number of retained candidates $K$
    & $10$ ($2,4,6,8,12$) \\
NMS suppression radius
    & $23.81$ ($12.32,7.94$) m \\
Coverage/localization radii
$(r_{\mathrm{tr}},r_{\mathrm{cov}},r_{\mathrm{loc}})$
& $(12,12,5)$ m \\
LM finite-difference step $h$
    & $0.1$ m \\
Maximum LM iterations
    & $20$ \\
Loss parameters $(\alpha,\beta,\tau,\sigma_H)$
    & $(2,4,0.1,7\,\mathrm{m})$ \\
Loss weights $(\lambda_D,\lambda_C)$
    & $(\text{0.7, 0.5})$ \\
Training settings (LR, batch, epochs)
    & ($10^{-3}$, $32$, $100$) \\
Number of Monte Carlo trials & 5,000 \\
Number of training samples
    & $10{,}000$ \\
\hline
\end{tabular}
\end{table}

\begin{figure*}[!t]
\centering
\includegraphics[width=7.2in]{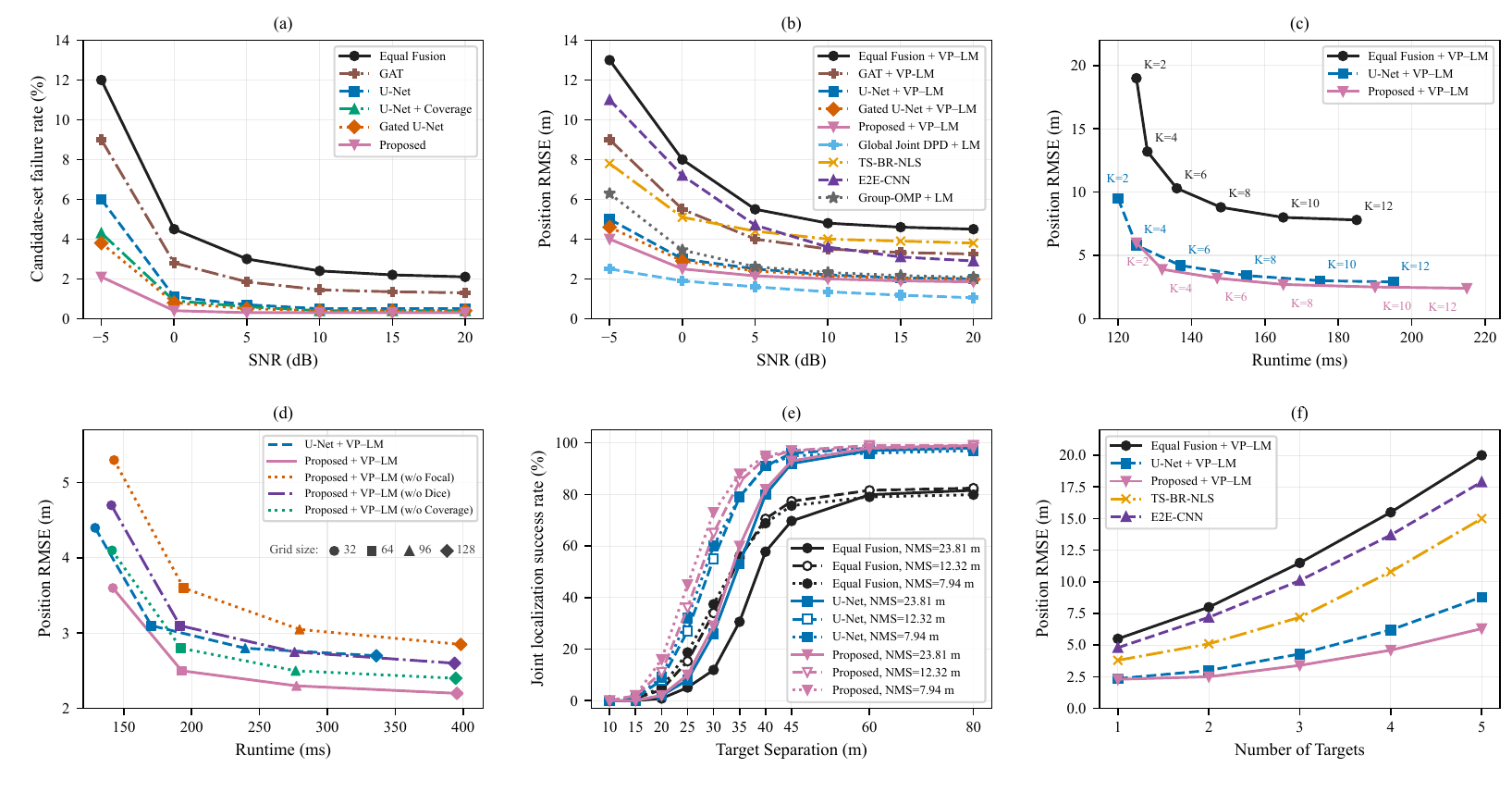}
\caption{Network ablation, localization performance,
and sensitivity analysis.
(a) Candidate-set failure rate versus SNR.
(b) Position RMSE versus SNR.
(c) Effect of candidate number $K$.
(d) Grid-resolution and loss-function ablations.
(e) Localization success versus target separation.
(f) RMSE versus target number.}
\label{fig:combined_results}
\end{figure*}

Fig.~\ref{fig:combined_results}(a) evaluates
the contributions of gated skip connections
and coverage loss. At $-5$ dB, the proposed
network achieves a candidate-set failure rate
of $2.1\%$, compared with $6.0\%$ for
conventional U-Net. The intermediate ablations
confirm the complementary benefits of both
components. The proposed network also
outperforms the graph attention network
(GAT)~\cite{velickovic2018graph},
particularly at low SNR. As shown in Fig.~\ref{fig:combined_results}(b),
the proposed VP--LM method achieves the lowest
RMSE among fusion-based approaches.
The GAT with the same
VP--LM backend exhibits higher RMSE than
U-Net + VP--LM, particularly at low SNR.
Group orthogonal matching pursuit (Group-OMP)
+ LM, based on group-sparse pursuit
\cite{Ali2014GroupOMP}, improves upon two-step
bistatic-range nonlinear least squares
(TS-BR-NLS)~\cite{liu2026sqp} but remains less accurate than the proposed method, particularly at low SNR. The end-to-end convolutional neural network
(E2E-CNN) also exhibits considerable degradation
at low SNR \cite{10888115}, whereas global joint
DPD with LM provides the best overall accuracy.
These results demonstrate the benefit of combining
learned candidate generation with model-based
refinement.

Fig.~\ref{fig:combined_results}(c) examines the localization accuracy--runtime tradeoff as $K$ varies at $0$ dB. Increasing $K$ reduces the position RMSE at the expense of higher computational cost, with diminishing
improvements beyond $K=8$. The proposed
method consistently outperforms the other fusion approaches, achieving an RMSE of approximately $2.5$ m at $K=10$, which provides a practical balance between accuracy and efficiency. 
Fig.~\ref{fig:combined_results}(d) evaluates
the accuracy--runtime tradeoff across different
grid resolutions and loss-function ablations
at $0$ dB. Increasing the grid resolution
reduces the RMSE at the cost of longer runtime,
with diminishing accuracy gains at finer grids.
The complete loss consistently achieves the
best accuracy. At $G=64$, removing the focal,
Dice, and coverage terms increases the RMSE
from $2.5$ m to $3.6$, $3.1$, and $2.8$ m,
respectively, demonstrating their complementary
contributions.

Fig.~\ref{fig:combined_results}(e) compares
joint localization success under different
target separations and NMS radii, where success
requires all matched position errors to be
below $r_{\mathrm{loc}}$. The success rates remain low for target separations below $20$ m but increase sharply
between $25$ and $40$ m. Reducing the NMS
radius improves success in this transition
region by retaining neighboring candidates.
For separations above $60$ m, the proposed
method approaches $100\%$ success, whereas
equal-weight fusion remains near $80\%$.
This improvement reflects better candidate
retention rather than increased intrinsic
radar resolution. As shown in Fig.~\ref{fig:combined_results}(f),
the RMSE increases with the number of targets
for all methods. Nevertheless, the proposed
method exhibits a slower error increase than
the competing approaches, demonstrating improved
robustness in multi-target scenarios.

Table~\ref{tab:runtime} reports the online runtimes of different methods. TS-BR-NLS is the fastest, while E2E-CNN is slightly faster than the proposed method but less accurate, particularly at low SNR. The runtime of candidate-based VP–LM methods increases with the target number due to joint screening and refinement. The proposed method introduces only modest overhead compared with U-Net + VP–LM. In contrast, global joint DPD requires approximately 14.05 s for two targets, while cases with $Q\geq3$ are omitted due to the prohibitive complexity of exhaustive joint search. These results illustrate the accuracy–complexity tradeoff achieved by restricting the joint search to learned candidates.

\begin{table}[!h]
\centering
\caption{Average Online Runtime Versus the Number of Targets (ms)}
\label{tab:runtime}
\setlength{\tabcolsep}{5pt}
\renewcommand{\arraystretch}{1.12}
\begin{tabular}{@{}lccccc@{}}
\hline
\textbf{Method}
& $\boldsymbol{Q=1}$
& $\boldsymbol{Q=2}$
& $\boldsymbol{Q=3}$
& $\boldsymbol{Q=4}$
& $\boldsymbol{Q=5}$ \\
\hline
TS-BR-NLS
& 28.36 & 45.71 & 75.28 & 115.64 & 170.93 \\

E2E-CNN
& 74.28 & 158.47 & 310.63 & 585.12 & 875.86 \\

GAT + VP--LM
& 84.39 & 258.71 & 360.23 & 721.42 & 1065.39 \\

Equal Fusion + VP--LM
& 78.32 & 166.41 & 328.76 & 610.57 & 890.24 \\

U-Net + VP--LM
& 80.71 & 170.28 & 332.35 & 620.82 & 910.39 \\

\textbf{Proposed + VP--LM}
& \textbf{82.46}
& \textbf{192.63}
& \textbf{336.29}
& \textbf{625.47}
& \textbf{930.58} \\

Global Joint DPD + LM
& 483.64 & 14045.07 & -- & -- & -- \\
\hline
\end{tabular}
\end{table}

\section{Conclusion}
\label{sec:conclusion}

This letter proposed a learning-assisted multi-target direct localization
framework for cooperative ISAC networks. A candidate-aware gated U-Net is
used to fuse distributed link-wise likelihood maps and reduce the global
search space, while VP-based screening and LM refinement exploit the original
complex observations to obtain physically consistent continuous-valued
position estimates. Simulation results demonstrate improved candidate
reliability and localization accuracy close to global joint DPD with much
lower computational cost. The results show the effectiveness of combining
learning-based spatial inference with model-based refinement for efficient
multi-target sensing in cooperative ISAC systems.

\bibliographystyle{IEEEtran}
\bibliography{ref.bib}

\end{document}